\documentclass[11pt,a4paper]{article}
\usepackage[T1]{fontenc}
\usepackage[utf8]{inputenc}
\usepackage{lmodern,microtype}
\usepackage[margin=2.3cm]{geometry}
\usepackage{amsmath,booktabs,graphicx,xcolor,siunitx}
\usepackage[numbers,sort&compress]{natbib}
\usepackage[font=small,labelfont=bf,labelsep=period]{caption}
\usepackage[colorlinks=true,allcolors=blue!50!black]{hyperref}
\newcommand{\Ef}{E_\mathrm{f}}
\newcommand{\Eb}{E_\mathrm{b}}
\newcommand{\kB}{k_\mathrm{B}}
\newcommand{\Thalf}{T_{1/2}}
\newcommand{\Gpp}{G''}
\newcommand{\repourl}{\url{https://github.com/SFETNI/alsi-dft-phase-field}}
\newcommand{\datadoi}{\href{https://doi.org/10.5281/zenodo.25559695}{doi:10.5281/zenodo.25559695}}
\graphicspath{{figures/}}
\hypersetup{pdftitle={When does the density functional matter for the microstructure?},pdfauthor={Seifallah Elfetni}}

\title{When does the density functional matter for the microstructure?\\[4pt]
\large Si diffusion in Al from first principles, propagated through a phase-field model of Si precipitation}
\author{Seifallah Elfetni\\[2pt]
\small Center for the Transformation of Chemistry (CTC), Puschstr.~6b, 04103 Leipzig, Germany\\
\small\href{mailto:seifallah.elfetni@ctc-germany.org}{seifallah.elfetni@ctc-germany.org}}
\date{}

\begin{document}
\maketitle

\begin{abstract}
\noindent
Diffusion coefficients from density functional theory (DFT) depend exponentially on the exchange-correlation functional, yet this dependence is rarely followed into a predicted microstructure. We compute the Si impurity diffusivity in fcc Al with the five-frequency model and two functionals, PBE and PBEsol. Both data sets enter a published Kim--Kim--Suzuki phase-field model of Si precipitation in laser powder bed fused AlSi10Mg heated from 400 to \SI{700}{K}. The two diffusivities differ by a factor of 27 at \SI{500}{K}. Precipitation hardly notices: the functional moves the temperature at which the matrix has lost half of its excess Si by less than \SI{5}{K}, whereas a threefold interface mobility or the absence of quenched-in vacancies moves it by about \SI{20}{K}. Coarsening above \SI{600}{K} reverses this order: with PBEsol, 45\,\% more interface remains at \SI{700}{K} than with PBE, or 22\,\% when the thin-interface correction of the model is not enlarged by its calibration. One length explains both regimes: the thickness of matrix whose diffusion resistance equals that of the interface reaction. While it is much larger than the distances between the precipitates, the interface reaction screens the diffusivity. It follows from the model inputs before any simulation and shows where better diffusion data are worth their cost. The diffusion prefactors rest on an assumed attempt frequency, and the simulations are two-dimensional.
\end{abstract}

\section{Introduction}

Phase-field models of precipitation need kinetic inputs that are seldom measured in the temperature range of a heat treatment: solute diffusivities, interface energies and interface mobilities. First-principles calculations are an established source for the first of these. Impurity diffusivities in Al follow from DFT vacancy formation energies, solute--vacancy binding and jump barriers combined in the five-frequency model \cite{Mantina2009,Simonovic2009,Wu2016}, and multiscale studies have carried first-principles energies into phase-field simulations of Al alloys \cite{Liu2019}.

The uncertainty of such atomistic inputs is rarely carried along \cite{Gabriel2021}. Uncertain thermodynamic parameters have been propagated through phase-field simulations \cite{Attari2020}, but we found no study that follows the functional behind a diffusivity into a microstructure. This contribution is easy to name and hard to remove. Vacancy formation energies of metals depend systematically on the exchange-correlation functional \cite{Shang2016,Medasani2015}, mainly because functionals describe the internal surface of the vacancy differently \cite{Nazarov2012}. For the vacancy in Al, a high-throughput study reports formation energies of \SI{0.49}{eV} with PBE and \SI{0.63}{eV} with PBEsol \cite{Wu2016}. Because formation and migration energies enter the diffusivity through an exponential, a difference of \SI{0.1}{eV} already changes it by a factor of about ten at \SI{500}{K}.

Whether a factor of ten matters for the microstructure depends on what limits the transformation. In a phase-field model with a finite interface mobility, the growth of a precipitate is resisted both by the reaction at the interface and by solute diffusion towards it. If the interface reaction is the slow step, a large change in diffusivity can leave the microstructure unchanged; if diffusion is the slow step, the same change propagates in full. Mixed-mode models of solid-state transformations express this competition through one parameter, built from the diffusivity, the interface mobility and the size of the growing phase \cite{Sietsma2004}. A diffusivity uncertainty therefore has no fixed consequence, and the useful question is in which part of a process window it matters.

\begin{figure}[t]
\centering
\includegraphics[width=\textwidth]{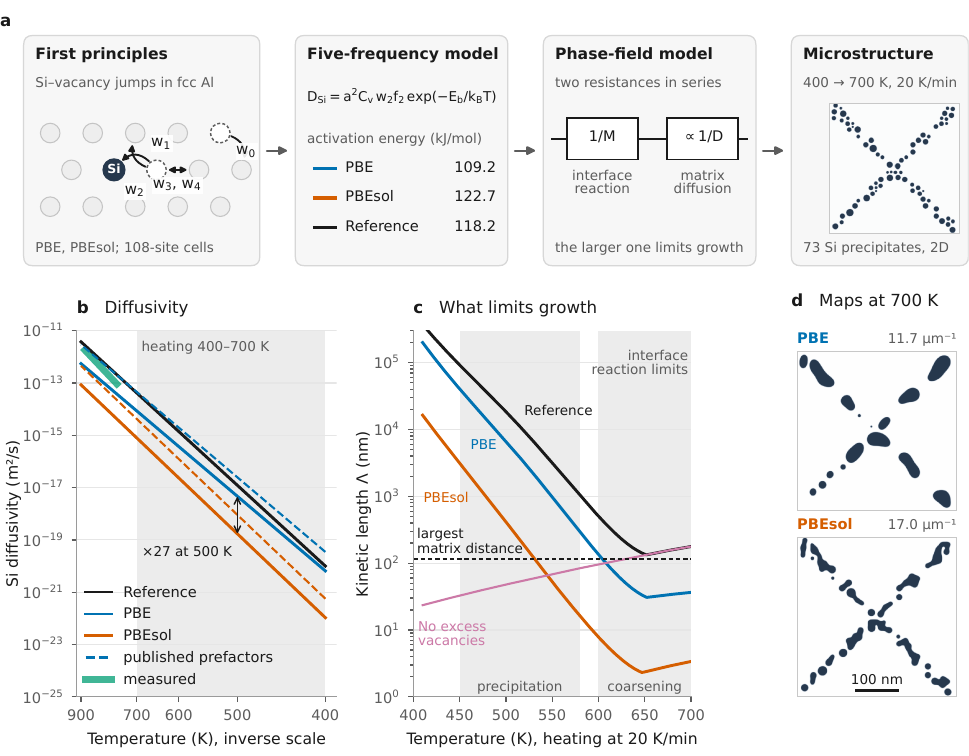}
\caption{The functional changes the Si diffusivity strongly, but it changes the microstructure only where diffusion limits the interface. (a) Workflow: DFT jump energies give the Si diffusivity through the five-frequency model; in the phase-field model, the interface reaction ($1/M$) and diffusion through the matrix act as two resistances in series; 73 Si precipitates along cell walls are heated from 400 to \SI{700}{K}. (b) Si diffusivity without quenched-in vacancies; dashed lines use published prefactors (\SI{16}{THz}, $1.2\,\kB$); the green line is the fit to the measurements of Ref.~\cite{Fujikawa1978} in their temperature range; the grey band is the heating range. (c) Kinetic length $\Lambda$, Eq.~(\ref{eq:length}), along the heating runs. Diffusion matters where $\Lambda$ is not large compared with the distances in the matrix, at most \SI{115}{nm} (dashed); grey bands mark the precipitation and coarsening ranges. (d) Si maps at \SI{700}{K} for the first arrangement, with the interface length per area $\ell$.}
\label{fig:overview}
\end{figure}

We answer this question for one case. We calculate the Si diffusivity in fcc Al with PBE and PBEsol and insert both results into the extended Kim--Kim--Suzuki (KKS) model of Si precipitation in AlSi10Mg made by laser powder bed fusion \cite{Fetni2024}. That model describes linear heating, quenched-in vacancies and Al--Si thermodynamics from the COST~507 database \cite{COST507}. We compare the effect of the functional with that of other uncertain inputs and identify the model quantity that decides which input matters (Fig.~\ref{fig:overview}a). The scope is deliberately narrow: one solute, one microstructure, one heating rate, two dimensions and no new experiment.

\section{Methods}

\subsection{First-principles calculations}

All calculations use Quantum ESPRESSO 7.3.1 \cite{Giannozzi2009,Giannozzi2017}, driven by Python scripts based on ASE \cite{Larsen2017}, with the PBE \cite{PBE1996} and PBEsol \cite{PBEsol2008} functionals. The pseudopotentials are the Al and Si entries of the SSSP~1.3.0 efficiency sets \cite{Prandini2018}, which originate from the pslibrary \cite{DalCorso2014}. Wave functions and density are expanded to \SI{30}{Ry} and \SI{240}{Ry}, with cold smearing \cite{Marzari1999} of \SI{0.02}{Ry}. The lattice constants of Al are \SI{4.039}{\angstrom} (PBE) and \SI{4.014}{\angstrom} (PBEsol), and all defect cells keep this constant.

Defects are placed in a $3\times3\times3$ cubic supercell with 108 sites. Atomic positions are relaxed on a $4\times4\times4$ k-point mesh until all forces fall below \SI{5e-4}{Ry/bohr}, and all energies are then recalculated on an $8\times8\times8$ mesh at these geometries. The vacancy formation energy $\Ef$ and the Si--vacancy binding energy $\Eb$, negative for attraction, are
\begin{align}
\Ef &= E^{\mathrm{vac}} - \tfrac{N-1}{N}\,E^{\mathrm{Al}}, &
\Eb &= E^{\mathrm{Si+vac}} + E^{\mathrm{Al}} - E^{\mathrm{Si}} - E^{\mathrm{vac}} ,
\end{align}
where $E^{\mathrm{Al}}$ is the energy of the perfect cell with $N$ sites and the superscripts name the defects in the other cells.

Three of the five jumps have a mirror-symmetric path: the vacancy jump in pure Al ($w_0$), the vacancy jump between two neighbours of the solute ($w_1$) and the Si--vacancy exchange ($w_2$). Their saddle points are obtained by a relaxation that preserves the symmetry of the midpoint, and each is confirmed by displacing the jumping atom by \SI{0.10}{\angstrom} along the path, after which the force must point away from the saddle. Jumps that dissociate the pair ($w_3$, to the second, third and fourth neighbour shells) and their reverse ($w_4$) are computed with the climbing-image nudged elastic band method \cite{Henkelman2000}, using three moving images and a force threshold of \SI{0.05}{eV/\angstrom}.

\subsection{Diffusivity}

In the five-frequency model the Si diffusivity is \cite{Mantina2009,Mantina2009b}
\begin{equation}
D_\mathrm{Si} = a^2\, e^{S_\mathrm{f}/\kB}\, e^{-(\Ef+\Eb)/\kB T}\, w_2\, f_2 ,\qquad
f_2 = \frac{2w_1+7Fw_3}{2w_1+2w_2+7Fw_3}, \qquad w_i=\nu\, e^{-E_i/\kB T},
\label{eq:five}
\end{equation}
where $a$ is the lattice constant, $S_\mathrm{f}$ the vacancy formation entropy and $F(w_4/w_0)$ Manning's function as given in Ref.~\cite{Mantina2009b}. There, the last term of the numerator lacks the factor $x=w_4/w_0$ that $F(0)=1$ requires; we use the corrected form and confirmed it with a random-walk simulation. The rates $w_3$ and $w_4$ are averages over the three shells, weighted by the number of jumps (2, 4 and 1). $D_0$ and the activation energy $Q$ are fitted between 500 and \SI{900}{K}.

\textbf{The prefactor is assumed, not calculated.} Without phonon calculations, the default uses $\nu=\SI{10}{THz}$ for all jumps and zero entropies. A second set, called ``published prefactors'', uses $\nu=\SI{16}{THz}$ and $S_\mathrm{f}=1.2\,\kB$ from Ref.~\cite{Simonovic2009}. This multiplies $D_0$ by 5.3 and leaves $Q$ unchanged.

\subsection{Phase-field model}

The model of Ref.~\cite{Fetni2024} describes the Si mole fraction $X$ with a Cahn--Hilliard equation and the phase with an order parameter $\eta$ (1 in diamond Si, 0 in the Al matrix) that follows an Allen--Cahn equation in the KKS formulation \cite{Kim1999}. Two parts matter here: the diffusivity and the interface kinetics. Quenched-in vacancies raise the diffusivity,
\begin{equation}
D(T,t)=\frac{X_\mathrm{v}(t)}{X_\mathrm{v}^\mathrm{eq}(T)}\,D_0\,e^{-Q/RT},
\end{equation}
where the vacancy fraction $X_\mathrm{v}$ starts at the equilibrium value of \SI{850}{K} and relaxes towards $X_\mathrm{v}^\mathrm{eq}$ over a sink distance of \SI{250}{nm}. The Allen--Cahn coefficient is
\begin{equation}
L = f_L\,\frac{\sigma}{\kappa^2}\left[\frac{1}{M}+\frac{\kappa\,\xi}{D\sqrt{2W}}\right]^{-1},
\label{eq:L}
\end{equation}
with the interface energy $\sigma$, the gradient coefficient $\kappa^2$, the barrier height $W$ and the interface mobility $M=M_0\exp(-Q_M/RT)$ with $Q_M=\SI{110}{kJ/mol}$. The factor $\xi=(19/30)\,\Gpp\Delta X^2/V_\mathrm{m}$ contains the curvature $\Gpp$ of the molar free energy of the matrix, the difference $\Delta X$ in Si content between precipitate and matrix, and the molar volume $V_\mathrm{m}$. The second term in the bracket is the thin-interface correction of the KKS model \cite{Kim1999}. With $f_L=1$ it cancels the kinetic error of the diffuse interface, and the interface moves with the mobility $M$. The calibrated value $f_L=0.01$ \cite{Fetni2024} lowers the effective mobility to about $f_LM$ but also leaves most of the correction uncancelled, which adds a second, artificial dependence on $D$. Section~\ref{sec:calibration} measures how much of the results rests on it.

The interface reaction competes with diffusion through the matrix. Per unit area, the reaction has the resistance $1/(f_LM)$, and a layer of matrix of thickness $d$ has the resistance $d\,\Gpp\Delta X^2/(V_\mathrm{m}D)$. The two are equal at the kinetic length
\begin{equation}
\Lambda = \frac{V_\mathrm{m}\,D}{f_L M\,\Gpp\,\Delta X^2} .
\label{eq:length}
\end{equation}
Where $\Lambda$ is much larger than the distance that Si has to travel, the interface reaction limits the transformation and screens the diffusivity; where it is comparable or smaller, the diffusivity counts. The ratio of $\Lambda$ to this distance plays the role of the mixed-mode parameter of Ref.~\cite{Sietsma2004}. Because $X_\mathrm{v}$ follows a scalar relaxation equation, $\Lambda$ depends only on the model inputs and the heating schedule. In the initial microstructure, points of the matrix lie on average \SI{37}{nm} and at most \SI{115}{nm} from the nearest precipitate.

We keep the calibrated factors of Ref.~\cite{Fetni2024}: 1 for the mobility, 2.15 for the interface energy (giving $\sigma\approx\SI{1.0}{J/m^2}$), 0.01 for the misfit strain and $f_L=0.01$. The periodic domain has $735\times735$ points spaced \SI{0.5}{nm} apart. It holds 73 Si precipitates with a mean radius of \SI{6.6}{nm} along the walls of a solidification cell, in a matrix with 2.5~at.\,\% Si, and is heated from 400 to \SI{700}{K} at \SI{20}{K/min}.

Three settings differ from the published procedure. The runs start from the equilibrium interface profile instead of a sharp one. The adaptive time stepping is replaced by $\Delta t=\min(\SI{0.074}{s},\,0.2\,V_\mathrm{m}/(LA))$, where $A=\Gpp/2$. The solver was rewritten for speed; its fields agree with the original code to \num{3e-15} after 8 steps on the full grid and to \num{7e-12} after complete heating runs on a smaller grid.

\subsection{Simulated cases}

The reference case uses the diffusion data stored in the model tables, $D_0=\SI{2.717e-5}{m^2/s}$ and $Q=\SI{118.18}{kJ/mol}$. All archived runs of that model \cite{FetniData2026} used these values, including the one behind the published maps; the time steps stored with the runs fix the diffusivity at two start temperatures and confirm this. The text of Ref.~\cite{Fetni2024} quotes the LDA values of Ref.~\cite{Mantina2009} instead, \SI{3.66e-6}{m^2/s} and \SI{111}{kJ/mol}. In the code these enter only the loss of excess vacancies; at \SI{650}{K} they give half the diffusivity of the tables, between the reference and PBE.

In the two DFT cases, $D_0$, $Q$ and the vacancy formation energy in $X_\mathrm{v}^\mathrm{eq}$ are replaced together. The other cases change one input of the reference: a mobility three times higher (also combined with PBEsol), no quenched-in vacancies, or an interface-energy factor of 1.0. The reference, PBE and PBEsol are each run for three arrangements, in which the same radii are assigned to the same positions in a different order. All other cases have one run, and one more run of the reference uses half the time step. This gives 16 runs in total. Four additional control runs are described in Sec.~\ref{sec:calibration}.

\subsection{Measures}

Three measures summarize each run. The \textbf{half-drop temperature} $\Thalf$ is the temperature at which the Si content of the matrix ($\eta<0.05$) has fallen half way from its value at \SI{405}{K} to its minimum. The \textbf{interface length per area} $\ell=\langle|\nabla\eta|\rangle$ falls as the structure coarsens and needs no counting. Finally, precipitates (regions with $\eta>0.5$ and at least 12 grid points) are followed between maps taken every \SI{10}{K}: a precipitate has \textbf{dissolved} if nothing in the next map overlaps with it, and has \textbf{merged} if it shares its successor with another precipitate.

\section{Results}

\subsection{Si diffusion in Al from PBE and PBEsol}

Table~\ref{tab:dft} lists the energies and Fig.~\ref{fig:overview}b the diffusivities. Numerical errors are small compared with the effect of the functional: $\Ef$ changes by \SI{2.4}{meV} between $8^3$, $10^3$ and $12^3$ k-points, by less than \SI{1}{meV} with a cutoff of \SI{40}{Ry}, and by less than \SI{7}{meV} in a 256-site cell (the last two tested on coarser k-point meshes). In every shell, $E_4-E_3$ agrees with the binding energy within \SI{13}{meV}, as detailed balance requires when Si and the vacancy do not interact beyond the first shell.

\begin{table}[t]
\centering\small
\caption{Energies (eV) and Arrhenius parameters for Si in Al. $E_i$ is the barrier of jump $w_i$; for $w_3$ and $w_4$ the three values refer to the 2nd, 3rd and 4th neighbour shell. Our $D_0$ rests on assumed prefactors. The published values use other settings: LDA with calculated phonons \cite{Mantina2009}, and PBE at $a=\SI{4.085}{\angstrom}$ \cite{Simonovic2009}. Their binding energies are given in our sign convention, and values printed in kJ/mol are converted.}
\label{tab:dft}
\begin{tabular}{@{}lcccc@{}}
\toprule
 & PBE & PBEsol & LDA \cite{Mantina2009} & PBE \cite{Simonovic2009}\\
\midrule
$\Ef$ (vacancy) & 0.651 & 0.756 & 0.71 & 0.745\\
$\Eb$ (Si-vacancy) & $-0.055$ & $-0.051$ & $-0.11$ & $-0.052$\\
$E_0$ & 0.600 & 0.629 & 0.58 & 0.511\\
$E_1$ & 0.526 & 0.548 & 0.52 & 0.477\\
$E_2$ & 0.519 & 0.561 & 0.55 & 0.456\\
$E_3$ & 0.663 / 0.617 / 0.623 & 0.692 / 0.644 / 0.652 & 0.66 & \\
$E_4$ & 0.604 / 0.565 / 0.556 & 0.637 / 0.595 / 0.588 & 0.55 & \\
\midrule
$Q$ for Si (kJ/mol) & 109.2 & 122.7 & 111 & 113\\
$D_0$ for Si (m$^2$/s) & \num{1.20e-6} & \num{1.13e-6} & \num{3.66e-6} & \\
$Q$ for Al (kJ/mol) & 120.8 & 133.6 & 124 & 121\\
\bottomrule
\end{tabular}
\end{table}

The functional changes $Q$ by \SI{13.5}{kJ/mol}, mostly through the vacancy formation energy (\SI{10}{kJ/mol}) and the Si exchange barrier (\SI{4}{kJ/mol}). As a result, the diffusivity with PBE exceeds that with PBEsol by a factor of 27 at \SI{500}{K}, 11 at \SI{700}{K} and 6.4 at \SI{900}{K}. This spread is far larger than the numerical errors above and, below about \SI{900}{K}, also larger than the factor of 5.3 between the two sets of prefactors.

The $Q$ of the model tables lies between the two functionals, but its diffusivity does not. With the default prefactors the tables exceed both, by a factor of 4.9 (PBE) and 52 (PBEsol) at \SI{700}{K}. With the published prefactors, PBE agrees with the tables within about 30\,\% between 700 and \SI{900}{K}; this agreement rests partly on a lower $Q$ compensated by a lower $D_0$ and is not a validation.

Published vacancy formation energies for Al with PBE range from 0.49 \cite{Wu2016} to \SI{0.75}{eV} \cite{Simonovic2009}, depending on the settings and the lattice constant. At nearly our lattice constant (\SI{4.040}{\angstrom}), Ref.~\cite{Simonovic2009} gives \SI{0.64}{eV}, close to our \SI{0.651}{eV}.

Experiment does not single out one functional. The measured vacancy formation energy, \SI{0.67 \pm 0.03}{eV} as cited in Refs.~\cite{Mantina2009,Wu2016}, favours PBE. The activation energy of Si diffusion measured between 753 and \SI{893}{K}, \SI{136 \pm 3}{kJ/mol} \cite{Fujikawa1978}, lies above both functionals and closer to PBEsol, while a critical assessment, as cited in Ref.~\cite{Simonovic2009}, gives \SI{117.6}{kJ/mol} \cite{Du2003}. The measured diffusivity itself favours PBE. In that temperature range, PBE lies below the measurements by a factor of 2.3 to 4.6 with the default prefactors and above them by 1.2 to 2.3 with the published ones; PBEsol lies below them by 21 to 30 and by 4.0 to 5.6, respectively (Fig.~\ref{fig:overview}b). The PBEsol case with default prefactors is therefore a low estimate of the diffusivity. Both functionals are carried forward, because their difference is the question of this paper.

\subsection{Precipitation is insensitive to the functional}

\begin{figure}[t]
\centering
\includegraphics[width=\textwidth]{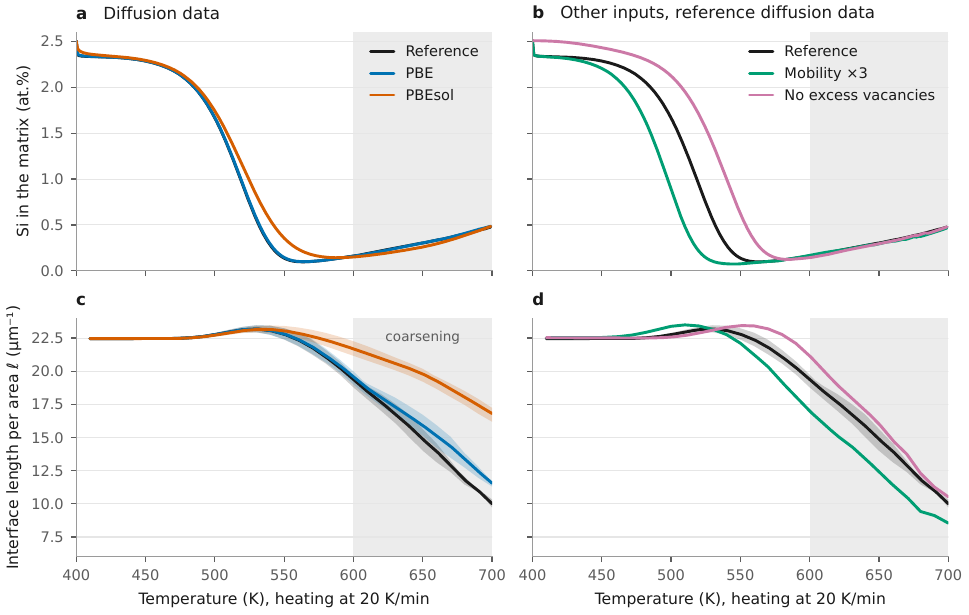}
\caption{Precipitation is set by the interface mobility and the vacancies; coarsening depends on the diffusion data. (a, b) Si in the matrix and (c, d) interface length per area $\ell$ during heating at \SI{20}{K/min}. Left: diffusion data; right: other inputs with the reference diffusion data. Lines for the reference, PBE and PBEsol are means of three arrangements and the bands show their range; the other lines are single runs. The grey band marks the coarsening range above \SI{600}{K}.}
\label{fig:evolution}
\end{figure}

In all runs the matrix loses its Si between about 450 and \SI{580}{K}, after which its Si content rises again with the solubility (Fig.~\ref{fig:evolution}a, b). The reference and PBE curves almost coincide. $\Thalf$ is 513.0 to \SI{513.2}{K} for the reference, 513.1 to \SI{513.3}{K} for PBE and 516.4 to \SI{516.6}{K} for PBEsol (Fig.~\ref{fig:ranking}a). At \SI{500}{K} the diffusivity in the PBEsol run is 44 times lower than in the reference, yet precipitation is delayed by little more than \SI{3}{K}.

Other inputs matter more. A mobility three times higher moves $\Thalf$ down to \SI{492.7}{K}, and the absence of quenched-in vacancies moves it up to \SI{531.9}{K}. The interface-energy factor has almost no effect (\SI{512.7}{K}).

Between 400 and \SI{600}{K}, 38 to 50 of the 73 precipitates disappear as separate particles. Every one of them merges with a neighbour, and none dissolves. These mergers reflect the close spacing of the precipitates along the cell walls (Fig.~\ref{fig:maps}) and are not coarsening by dissolution.

\subsection{Coarsening depends on the functional}

\begin{figure}[t]
\centering
\includegraphics[width=\textwidth]{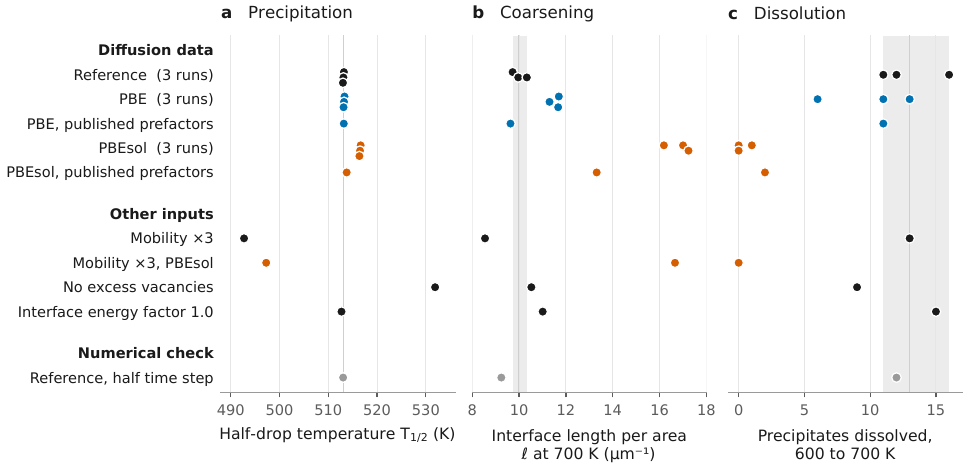}
\caption{The ranking of the inputs depends on the stage. Each dot is one run; overlapping dots are offset vertically. Colours give the diffusion data (black: reference, blue: PBE, orange: PBEsol). The grey band is the range of the three reference runs and the vertical line their mean. (a) Half-drop temperature $\Thalf$. (b) Interface length per area $\ell$ at \SI{700}{K}. (c) Precipitates that dissolve between 600 and \SI{700}{K}.}
\label{fig:ranking}
\end{figure}

Above \SI{600}{K} small precipitates begin to dissolve, and here the functional matters. Between 600 and \SI{700}{K}, 11 to 16 precipitates dissolve in the reference, 6 to 13 with PBE, and at most one with PBEsol (Fig.~\ref{fig:ranking}c). The ranges of the reference and PBE overlap, so counting does not separate these two cases.

\begin{figure}[t]
\centering
\includegraphics[width=0.72\textwidth]{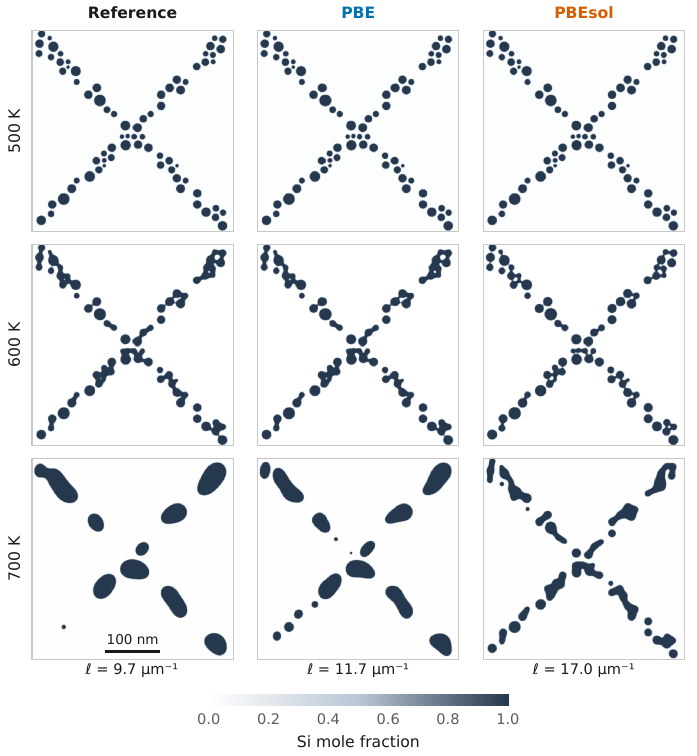}
\caption{The microstructures separate only during coarsening. Si distribution at 500, 600 and \SI{700}{K} for the first arrangement. At 500 and \SI{600}{K} the three cases look alike; at \SI{700}{K} the reference and PBE give rounded precipitates, whereas PBEsol keeps the chains formed by merging. The interface length per area $\ell$ is given below the \SI{700}{K} maps.}
\label{fig:maps}
\end{figure}

The interface length does (Figs.~\ref{fig:evolution}c and \ref{fig:ranking}b). It starts at about \SI{22.5}{\per\micro\metre} in every run. At \SI{700}{K} it is 9.7 to \SI{10.3}{\per\micro\metre} for the reference, 11.3 to \SI{11.7}{\per\micro\metre} for PBE and 16.2 to \SI{17.2}{\per\micro\metre} for PBEsol. On average, PBE keeps about 15\,\% more interface than the reference and PBEsol about 68\,\% more, so that PBEsol leaves about 45\,\% more interface than PBE. The PBE effect is consistent but small, about three times the change caused by halving the time step. The maps at \SI{700}{K} show the same contrast: rounded precipitates for the reference and PBE, chains left by merging for PBEsol (Fig.~\ref{fig:maps}).

The prefactor matters at this stage as well. With the published prefactors, $\ell$ falls to \SI{9.6}{\per\micro\metre} for PBE, close to the reference, and to \SI{13.3}{\per\micro\metre} for PBEsol, still well above it. A higher mobility does not restore coarsening with PBEsol (\SI{16.7}{\per\micro\metre}).

Other inputs also change the interface length, but less than PBEsol does. With the reference diffusion data, $\ell$ is \SI{8.5}{\per\micro\metre} for the higher mobility, \SI{10.5}{\per\micro\metre} without quenched-in vacancies and \SI{11.0}{\per\micro\metre} for the lower interface energy. The first and last are single runs with shifts as large as that of PBE, so for PBE the functional is one of several inputs of similar weight; only PBEsol stands apart.

\subsection{The kinetic length explains the switch}

Figure~\ref{fig:overview}c shows why the ranking changes. At \SI{500}{K}, $\Lambda$ is \SI{18}{\micro\metre} for the reference, \SI{6.7}{\micro\metre} for PBE and \SI{0.42}{\micro\metre} for PBEsol, in all cases more than the largest distance in the matrix. The interface reaction limits precipitation, and even a diffusivity 44 times lower changes little. During further heating the mobility rises while the excess vacancies anneal out, and $\Lambda$ shrinks. It falls below \SI{115}{nm} at \SI{531}{K} with PBEsol and at \SI{604}{K} with PBE, whereas the reference stays above this value throughout. At \SI{650}{K}, $\Lambda$ is 136, 32 and \SI{2.4}{nm}: during coarsening the reference is still limited mostly by the interface, PBE is in the mixed regime, and PBEsol is controlled by diffusion.

The composition maps test this picture independently of Eq.~(\ref{eq:length}). If the interface limits precipitation, the matrix must be flat; if diffusion does, Si must be depleted next to the precipitates. We therefore compare the supersaturation within \SI{5}{nm} of a precipitate with that far away. At \SI{510}{K} the ratio is 99 to 100\,\% for the reference and PBE, but 78\,\% for PBEsol.

\begin{figure}[t]
\centering
\includegraphics[width=\textwidth]{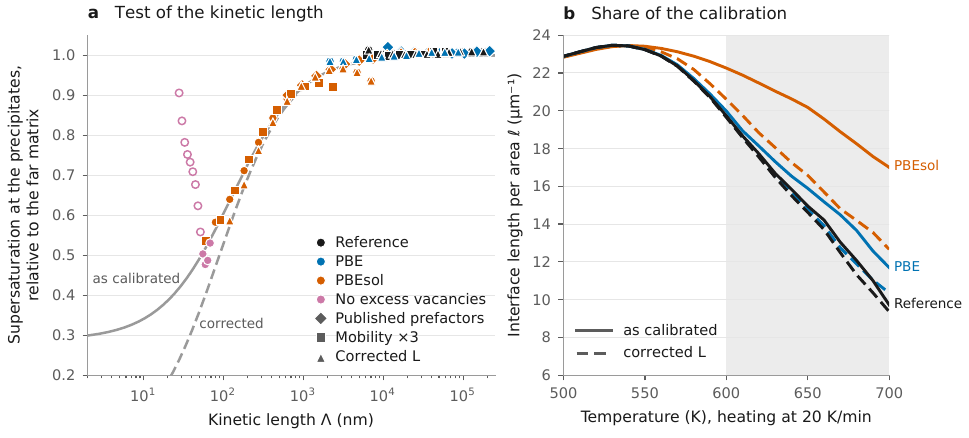}
\caption{The kinetic length predicts how strongly the interface reaction screens diffusion, and the calibration enlarges the effect of the functional. (a) Si supersaturation within \SI{5}{nm} of the precipitates relative to that far away, against $\Lambda$. Each symbol is one map between 430 and \SI{550}{K} with at least 20\,\% of the initial supersaturation left. Colours give the diffusion data, shapes the other changes. Open symbols: Si has diffused less than \SI{37}{nm}, the mean matrix distance. Lines: Eq.~(\ref{eq:screening}) with $d=\SI{89}{nm}$ and $\delta=\SI{36}{nm}$ (solid) or $\delta=0$ (dashed); only $d$ is fitted, and only to the calibrated runs. (b) Interface length per area with $L$ as calibrated, Eq.~(\ref{eq:L}), and with the corrected $L$ of Sec.~\ref{sec:calibration}, for the first arrangement. The grey band marks the coarsening range.}
\label{fig:criterion}
\end{figure}

Figure~\ref{fig:criterion}a collects this ratio for eight cases during precipitation. Two resistances in series predict
\begin{equation}
\frac{X_\mathrm{near}-X_\mathrm{eq}}{X_\mathrm{far}-X_\mathrm{eq}} = \frac{\Lambda+\delta}{\Lambda+\delta+d} ,
\label{eq:screening}
\end{equation}
where $d$ is the distance between the two regions, $X_\mathrm{eq}$ the solubility of Si in the matrix, and $\delta=\SI{36}{nm}$ the matrix thickness equivalent to the uncancelled part of the correction in Eq.~(\ref{eq:L}). A single fitted value, $d=\SI{89}{nm}$, describes all cases with a root-mean-square deviation of 0.014, while $\Lambda$ varies over almost four orders of magnitude. It is close to the \SI{96}{nm} measured in the initial map. Diffusivity and mobility thus act on precipitation through their ratio, as Eq.~(\ref{eq:length}) states.

The run without quenched-in vacancies marks the limit of this description. Its diffusivity at \SI{500}{K} is about 390 times lower than in the reference, and its $\Lambda$ of \SI{48}{nm} is below the largest matrix distance. At first Si has not had time to diffuse across the matrix, and the points lie above the curve (open symbols); they join it once the diffusion distance exceeds the mean matrix distance. This is the one case in which the diffusivity delays precipitation appreciably.

\subsection{Part of the coarsening effect comes from the interface calibration}
\label{sec:calibration}

With $f_L=0.01$, Eq.~(\ref{eq:L}) leaves most of the thin-interface correction uncancelled, which acts like \SI{36}{nm} of additional matrix for the interface kinetics. We measured its share with control runs of the first arrangement. They keep the calibrated mobility $f_LM$ but give the correction its proper weight, $L=(\sigma/\kappa^2)\,[1/(f_LM)+\kappa\xi/(D\sqrt{2W})]^{-1}$. The kinetic length is the same in both forms, and the maps of the control runs follow Eq.~(\ref{eq:screening}) with $\delta=0$ and the same $d$ (triangles in Fig.~\ref{fig:criterion}a).

The conclusion on precipitation is unchanged: $\Thalf$ is \SI{513.1}{K} for the reference, \SI{513.2}{K} for PBE and \SI{515.2}{K} for PBEsol. Coarsening remains sensitive to the functional, but less so (Fig.~\ref{fig:criterion}b). At \SI{700}{K}, $\ell$ changes from 9.7 to \SI{9.4}{\per\micro\metre} for the reference, from 11.7 to \SI{10.4}{\per\micro\metre} for PBE and from 17.0 to \SI{12.7}{\per\micro\metre} for PBEsol. PBEsol then leaves 22\,\% more interface than PBE instead of 45\,\%, and 35\,\% more than the reference instead of 75\,\%. Three precipitates now dissolve with PBEsol above \SI{600}{K}, against 12 in the reference. Another run uses Eq.~(\ref{eq:L}) with the reference diffusivity and applies the PBEsol diffusivity only in the Cahn--Hilliard equation. It gives nearly the same interface length (\SI{12.8}{\per\micro\metre}), so the remaining effect is due to diffusion through the matrix. The larger values of the preceding sections hold for the model as calibrated in Ref.~\cite{Fetni2024}.

\subsection{Numerical checks}

Halving the time step of the reference changes $\Thalf$ by \SI{0.2}{K}, the matrix Si by at most 0.016~at.\,\%, the interface length at \SI{700}{K} by 5\,\% and the final number of precipitates by one; differences of one or two precipitates are therefore not interpreted. Total Si is conserved in all runs, including the control runs, and the order parameter stays at 1 inside the precipitates. Two other definitions of the precipitation temperature (matrix Si of 1.25~at.\,\%, steepest drop) change the size of the shifts by less than \SI{3}{K} and keep the ranking.

\section{Discussion}

\subsection{When are better diffusion data worth their cost?}

For this model and heating cycle the inputs fall into two groups. The interface mobility and the vacancy content set the time of precipitation; the diffusivity, and with it the functional and the prefactor, controls how far the structure coarsens before \SI{700}{K}. For a prediction of coarsening or particle spacing after heating, the \SI{0.1}{eV} between the vacancy formation energies of two functionals is a relevant uncertainty. For the timing of precipitation it is not, and as long as the interface mobility is a fitted number, more effort on DFT diffusion data would not improve that prediction.

The kinetic length turns this observation into a criterion that can be checked before a simulation. Equation~(\ref{eq:length}) needs only the model inputs and the temperature history, and the distances follow from the initial microstructure. Where $\Lambda$ stays well above these distances over the process window of interest, uncertainty in the diffusivity is screened, and effort is better spent on the mobility and the vacancy kinetics. Where $\Lambda$ falls below them, the diffusivity, and hence the choice of functional and of prefactor, propagates to the microstructure. The criterion is not specific to the KKS model, since any description that combines an interface mobility with diffusion has such a length. Its value here depends on the calibrated mobility $f_LM$, for which no independent measurement is known to us.

The ranking compares changes that are not equally probable. The spread between PBE and PBEsol is a rough measure of the DFT uncertainty; the factor of 3 on the mobility is a test value, because we know of no measured uncertainty for it; and the case without quenched-in vacancies is a limit rather than an error estimate.

\subsection{Scope and limitations}

The attempt frequency and the entropies are assumed. For self-diffusion in Cu, Ag and Ni, a simple estimate of the prefactor was found acceptable only for Cu \cite{Hargather2022}. Phonon calculations would therefore close the largest gap in the DFT part and could shift the interface length at \SI{700}{K}, as the runs with published prefactors show. On the phase-field side, the factor $f_L=0.01$ was calibrated together with the other factors of Ref.~\cite{Fetni2024} and was not refitted for the new diffusion data, so a different calibration would move the crossover temperature. The control runs of Sec.~\ref{sec:calibration} show that the way in which $f_L$ enters also changes the size of the coarsening effect; they cover one arrangement only. The model also uses its own fixed diffusivities for the annihilation of vacancies, which we did not replace; the vacancy content therefore follows the functional only through the formation energy.

The simulations are two-dimensional, with 73 precipitates and one heating rate. The three arrangements share positions and radii and are therefore not independent; independent microstructures would probably scatter more, and cases with a single run carry no range. Precipitates are present from the start, nucleation and Mg are not modelled, and no comparison with experiment is made.

\section{Conclusions}

The activation energy for Si diffusion in fcc Al is \SI{109.2}{kJ/mol} with PBE and \SI{122.7}{kJ/mol} with PBEsol; the functional is the largest uncertainty found for $Q$, while the absolute diffusivity also depends on assumed prefactors. Propagated through a phase-field model of Si precipitation during heating, this choice moves precipitation by only a few kelvin, less than a threefold interface mobility or the quenched-in vacancies, but it matters for coarsening above \SI{600}{K}, where PBEsol leaves about 45\,\% more interface than PBE. About half of this difference comes from the calibrated form of the interface kinetics; without it, 22\,\% remain.

The kinetic length of the interface reaction explains both results. Compared with the distances between the precipitates, it indicates for a given process window, and before any simulation, whether better first-principles diffusion data are worth their cost. These conclusions hold for one solute, two dimensions and one heating rate, and the prefactors remain to be computed from phonons.

\section*{Data and code availability}
\begin{sloppypar}
The scripts, the DFT summaries and the simulation settings are available at \repourl. All DFT inputs and outputs and the results of the 16 simulations and of the four control runs are archived at \datadoi, together with a copy of the code. A script recomputes the calculated numbers quoted in this paper from these data. The phase-field model and earlier simulation data are described in Refs.~\cite{Fetni2024,FetniData2026}. The thermodynamic tables are derived from COST~507 \cite{COST507}, whose report allows reproduction if the source is acknowledged.
\end{sloppypar}

\section*{Acknowledgements}
The author gratefully acknowledges the computing time made available on the high-performance computer at the NHR Center of TU Dresden. This center is jointly supported by the Federal Ministry of Research, Technology and Space of Germany and the state governments participating in the NHR (\url{www.nhr-verein.de/unsere-partner}).

\bibliographystyle{unsrtnat}
\bibliography{refs}
\end{document}